\documentclass[11pt,letterpaper]{article}

\usepackage[T1]{fontenc}
\usepackage[utf8]{inputenc}
\usepackage{lmodern}
\usepackage{microtype}
\usepackage{indentfirst}
\usepackage{titlesec}
\usepackage{tocloft}
\usepackage{float}
\usepackage{tabularx}
\usepackage{booktabs}
\usepackage{placeins}
\usepackage{needspace}

\usepackage[margin=1in]{geometry}
\usepackage{amsmath,amssymb,amsthm,mathtools}
\usepackage{mathrsfs}
\usepackage{bm}
\numberwithin{equation}{section}
\allowdisplaybreaks[3]
\usepackage{graphicx}
\usepackage{caption}
\usepackage{subcaption}

\usepackage[colorlinks=true,linkcolor=blue,citecolor=blue,urlcolor=blue]{hyperref}

\usepackage[numbers,sort&compress]{natbib}

\theoremstyle{definition}

\theoremstyle{remark}

\newenvironment{widetext}{}{}

\newcommand{\dd}{\mathrm{d}}
\newcommand{\Pf}{\operatorname{Pf}}

\newcommand{\bnabla}{\bm{\nabla}}
\newcommand{\xv}{\bm{x}}
\newcommand{\xp}{\bm{x}'}
\newcommand{\zv}[1]{\bm{z}_{#1}}

\newcommand{\Ic}[4]{\mathscr I_{#1#2;#3#4}}
\newcommand{\sumtrip}{\sum_{B\ne C}\sum_{D\ne B,C}}

\titleformat{\section}
  {\normalfont\Large\bfseries}
  {\thesection}{0.75em}{}
\titleformat{\subsection}
  {\normalfont\large\bfseries}
  {\thesubsection}{0.65em}{}
\titleformat{\subsubsection}
  {\normalfont\normalsize\bfseries}
  {\thesubsubsection}{0.65em}{}
\titlespacing*{\subsubsection}{0pt}{1.6ex plus 0.4ex minus 0.2ex}{0.6ex}
\titlespacing*{\section}{0pt}{2.4ex plus 0.8ex minus 0.2ex}{1.2ex}
\titlespacing*{\subsection}{0pt}{1.8ex plus 0.6ex minus 0.2ex}{0.8ex}

\newcommand{\setupappendixstyle}{%
  \titleformat{\section}{\normalfont\Large\bfseries}{Appendix \thesection}{0.75em}{}%
  \addtocontents{toc}{\protect\renewcommand{\protect\cftsecpresnum}{Appendix\space}}%
  \addtocontents{toc}{\protect\renewcommand{\protect\cftsecaftersnum}{\protect\quad}}%
  \addtocontents{toc}{\protect\setlength{\protect\cftsecnumwidth}{8.0em}}%
}

\title{\textbf{Fully Analytic 2PN Metric and Equations of Motion for 
      Point-Mass \(N\)-Body Systems in Harmonic Coordinates}}
\author{
  Hongkun Huang\textsuperscript{1,2}%
  \thanks{ \href{mailto:hhongkun2024@lzu.edu.cn}{hhongkun2024@lzu.edu.cn}}
  \qquad
  Jie Yang\textsuperscript{1,2}%
  \thanks{Corresponding author: \href{mailto:yangjiev@lzu.edu.cn}{yangjiev@lzu.edu.cn}}
  \qquad
  Wei-Tou Ni\textsuperscript{1,3}%
  \thanks{ \href{mailto:niweidou@lzu.edu.cn}{niweidou@lzu.edu.cn}}
  \\[0.8em]
  \parbox{0.92\textwidth}{\centering\small\itshape
    \textsuperscript{1}Lanzhou Center for Theoretical Physics,
    Key Laboratory of Theoretical Physics of Gansu Province,
    Key Laboratory of Quantum Theory and Applications of MoE,
    Gansu Provincial Research Center for Basic Disciplines of Quantum Physics,
    Lanzhou University, Lanzhou 730000, China \\
    \textsuperscript{2}Institute of Theoretical Physics \& Research Center of
    Gravitation, School of Physical Science and Technology,
    Lanzhou University, Lanzhou 730000, China \\
    \textsuperscript{3}International Centre for Theoretical Physics
    Asia-Pacific, University of Chinese Academy of Sciences,
    Beijing 100190, China
  }
}
\date{}

\renewcommand{\thesection}{\arabic{section}}
\renewcommand{\thesubsection}{\thesection.\arabic{subsection}}

\begin{document}
\maketitle

\begin{abstract}
We obtain a fully analytic formulation of the second
post-Newtonian (2PN) metric and equations of motion for general
systems of nonspinning point masses in harmonic coordinates.
The remaining integral contribution to the scalar potential
in our previous formulation is evaluated in closed form,
thereby completing the analytic 2PN metric at field points
away from the particles. By differentiating the resulting
potential and evaluating the Hadamard finite parts at the
particle positions, we obtain explicit 2PN equations of motion
in terms of the particle masses, positions, and velocities,
with no remaining spatial integrals. The calculation builds on
the recent analytic evaluation of an integral arising in the
Arnowitt--Deser--Misner (ADM) four-point correlation function.
We compare the analytic accelerations with numerical evaluations
of the original integral representation.
\end{abstract}

\clearpage
\tableofcontents
\clearpage

\section{Introduction}
\label{sec:introduction}

The post-Newtonian (PN) approximation provides a
systematic framework for describing relativistic
gravitational dynamics in the regime of slow motion
and weak interbody gravity~\cite{PoissonWill2014,
FutamaseItoh2007,Blanchet2024,SchaeferJaranowski2024}.
A consistent PN description of gravitational $N$-body
systems requires nonlinear many-body interactions
beyond a superposition of isolated two-body
corrections~\cite{Will2014}.
Such interactions are relevant to high-precision
celestial mechanics and relativistic
$N$-body dynamics~\cite{Fienga2024,Will2014}.

Relativistic reference systems have been developed within
the Brumberg--Kopeikin~\cite{BrumbergKopeikin1989Earth,
BrumbergKopeikin1989Frames} and
Damour--Soffel--Xu~\cite{PhysRevD.43.3273,PhysRevD.45.1017,
PhysRevD.47.3124,PhysRevD.49.618} frameworks.
The PN dynamics of extended bodies with arbitrary mass
and spin multipoles have also been formulated in terms
of covariant equations of motion and an
$N$-body Lagrangian~\cite{Kopeikin2019Multipoles,
Kopeikin2020Lagrangian}.

The first post-Newtonian (1PN) dynamics of point-mass
systems are described by the Einstein--Infeld--Hoffmann
equations~\cite{EIH1938}.
Early investigations at second post-Newtonian (2PN)
order include the work of Ohta \textit{et al.}
on many-body gravitational
potentials~\cite{10.1143/PTP.50.492,10.1143/PTP.51.1220}
and that of Damour and Sch\"afer on point-mass
Lagrangians in different coordinate
systems~\cite{1985Lagrangians}.
Sch\"afer derived the 2PN three-body Hamiltonian
in the Arnowitt--Deser--Misner (ADM)
gauge~\cite{SCHAFER1987336},
with subsequent corrections to the three-body
reduction of the four-body
potential~\cite{LoustoNakano2008,GalavizBrugmann2011}.
Chu obtained the general 2PN $N$-body effective
Lagrangian using perturbative field theory,
up to certain unevaluated spatial
integrals~\cite{Chu2009NBody2PN}.

Recently, Heinze, Sch\"afer, and Br\"ugmann reduced
the general ADM 2PN $N$-body Hamiltonian to explicit
terms and a single remaining integral in the
four-point correlation function, and developed
methods for its numerical evaluation and the
integration of the equations of
motion~\cite{Heinze2026a}.
They subsequently evaluated this integral in
closed form, completing the analytic 2PN
$N$-body Hamiltonian~\cite{Heinze2026b}.

In a complementary harmonic-coordinate approach,
we previously derived a computable formulation of
the general point-mass 2PN equations of
motion~\cite{y8nj-tmz3}, based on the PN metric
and Hadamard regularization
framework~\cite{BlanchetFayePonsot1998,
BlanchetFaye2000}.
The acceleration was reduced to closed-form
terms and a single remaining integral contribution,
$(I_i)_A$, arising from the scalar potential
$\widehat X$.
Although the remaining harmonic-coordinate
potential and the ADM four-point integral have
different derivative structures, the closed-form
result of Ref.~\cite{Heinze2026b} provides the
basis for the present calculation.

In this paper, we complete the analytic formulation
of the 2PN metric and equations of motion for general
systems of nonspinning point masses in harmonic
coordinates.
We first evaluate the remaining contribution to
$\widehat X$ by distributional integration by parts
and reduction to the known four-point integral
and closed-form corrections.
Together with the previously known potentials,
this yields the complete analytic 2PN near-zone
metric away from the particles.
We then differentiate the resulting potential
and evaluate the Hadamard finite parts at the
particle positions, obtaining explicit equations
of motion in terms of particle masses, positions,
and velocities, with no remaining spatial
integrals or finite-part operations.
The analytic accelerations are validated against
numerical evaluations of the original integral
representation.

Section~\ref{sec:notation} introduces our notation,
and Sec.~\ref{sec:eom} presents the theoretical
framework and main results.
Sections~\ref{sec:setup} and \ref{sec:particle}
derive the remaining potential and the
corresponding particle accelerations, respectively.
Section~\ref{sec:validation} presents the numerical
comparisons, and Sec.~\ref{sec:conclusion}
concludes the paper.

\section{Notation and conventions}
\label{sec:notation}

Uppercase Latin indices label particles,
whereas $i,j,k,\ldots$ denote Cartesian components:
\[
 A,B,C,D,\ldots \in \{1,\ldots,N\},
 \qquad i,j,k,\ldots \in \{1,2,3\}.
\]
The mass, position, and velocity of particle $A$ are denoted by
$m_A$, $\zv A$, and $\bm v_A$, respectively.
The particle positions are assumed to be pairwise distinct.
Repeated Cartesian indices are summed, whereas sums over
particle indices are written explicitly.

At a fixed coordinate time, $\xv$ and $\xp$ denote an
independent field point and an integration point, respectively.
The relevant distances and unit vectors are defined by
\begin{align*}
 r_A &= |\xv-\zv A|,
 & r'_A &= |\xp-\zv A|,\\
 r_{AB} &= |\zv A-\zv B|,
 & \bm n_{AB} &= \frac{\zv A-\zv B}{r_{AB}},
\end{align*}
where $A\ne B$ in the second line.

The derivatives $\partial_i=\partial/\partial x^i$,
$\partial'_i=\partial/\partial x'^i$, and
$(\partial_A)_i=\partial/\partial z_A^i$
act on the field point, integration point, and particle
coordinates, respectively, with the other independent
variables held fixed.
The corresponding gradients are denoted by
$\bnabla_{\xv}$, $\bnabla_{\xp}$, and $\bnabla_A$,
and the corresponding Laplacians by
$\Delta_{\xv}$, $\Delta_{\xp}$, and $\Delta_A$.

\section{The 2PN metric and equations of motion}
\label{sec:eom}

\subsection{Harmonic-coordinate metric and equations of motion}

In our previous work~\cite{y8nj-tmz3} (hereafter Paper I),
we obtained explicit expressions for all contributions to
the conservative 2PN metric of nonspinning point-mass
$N$-body systems in harmonic coordinates, except for one
integral contribution to the scalar potential $\widehat X$.
The near-zone metric through 2PN order is given in the
standard potential representation~\cite{BlanchetFayePonsot1998} by
\begin{align}
 g_{00}={}&-1+\frac{2V}{c^2}-\frac{2V^2}{c^4}
 +\frac{8}{c^6}\left(\widehat X+V_iV_i+\frac{V^3}{6}\right)
 +O(c^{-8}),\nonumber\\
 g_{0i}={}&-\frac{4V_i}{c^3}-\frac{8\widehat R_i}{c^5}
 +O(c^{-7}),\nonumber\\
 g_{ij}={}&\delta_{ij}\left(1+\frac{2V}{c^2}
 +\frac{2V^2}{c^4}\right)+\frac{4\widehat W_{ij}}{c^4}
 +O(c^{-6}).
 \label{eq:metric-X}
\end{align}
The scalar potential is decomposed as
\begin{equation}
 \widehat X=\widehat X_{\mathrm{cl}}+\widehat X_{\mathrm{nc}},
 \qquad
 \delta g_{00}^{\mathrm{nc}}=\frac{8}{c^6}\widehat X_{\mathrm{nc}}.
 \label{eq:metric-nc-split}
\end{equation}
Here $\mathrm{cl}$ and $\mathrm{nc}$ denote the closed-form
and non-closed-form contributions, respectively,
as identified in Paper I.

The relation between the non-closed potential and the
corresponding acceleration contribution was established
in Paper I:
\begin{equation}
 (I_i)_A=\bigl(\partial_i\widehat X_{\mathrm{nc}}\bigr)_A,
 \label{eq:I-metric-gradient}
\end{equation}
where the derivative is taken with respect to the
independent field point $\xv$ before evaluating the
Hadamard finite part at $\xv=\zv A$, denoted by the
subscript $A$.

The conservative equations of motion through 2PN order are
written as
\begin{equation}
 \frac{\dd z_A^i}{\dd t}=v_A^i,\qquad
 \frac{\dd v_A^i}{\dd t}
 =(a_A^{\mathrm N})^i
 +\frac{1}{c^2}(a_A^{\mathrm{1PN}})^i
 +\frac{1}{c^4}(a_A^{\mathrm{2PN}})^i
 +O(c^{-6}),
 \label{eq:eom-general}
\end{equation}
where the Newtonian acceleration is
\begin{equation}
 (a_A^{\mathrm N})^i
 =-\sum_{B\ne A}\frac{Gm_B}{r_{AB}^2}n_{AB}^i.
 \label{eq:a-newtonian}
\end{equation}
The 1PN acceleration coefficient and all but one
contribution to the 2PN acceleration coefficient
were obtained explicitly in terms of particle variables
in Paper I. The 2PN coefficient is decomposed as
\begin{equation}
 (a_A^{\mathrm{2PN}})^i
 =(a_A^{\mathrm{2PN,cl}})^i+(a_A^{\mathrm{2PN,nc}})^i,
 \qquad
 (a_A^{\mathrm{2PN,nc}})^i=4(I_i)_A.
 \label{eq:a-2pn-split}
\end{equation}
Here $(a_A^{\mathrm{2PN,cl}})^i$ contains the known
closed-form terms, with the required order reduction
already performed.
The remaining integral contribution is given by
\begin{equation}
 \begin{aligned}
 (I_k)_A={}&\frac{G^3}{4\pi}
 \sum_{B\ne C}\sum_{D\ne B,C}m_Bm_Cm_D
 \Pf\!\int_{\mathbb R^3}\dd^3x'\,\\
 &\times(\partial_B)_i(\partial_C)_j\ln\!\left(r'_B+r'_C+r_{BC}\right)
 (\partial_A)_k\frac{1}{r'_A}
 (\partial_D)_i(\partial_D)_j\frac{1}{r'_D}.
 \end{aligned}
 \label{eq:I-original}
\end{equation}
The sums run over ordered triples of mutually distinct
source labels $B,C,D$, whereas the target label $A$
may coincide with any one of them.
Each particle derivative acts only on its associated
factor.
The symbol $\Pf$ denotes the Hadamard finite part;
the singular second derivative of $1/r'_D$ is interpreted
using the distributional prescription adopted in Paper I.

The results of Paper I thus leave two analytic tasks:
the closed-form evaluation of $\widehat X_{\mathrm{nc}}$
at field points away from the particles, and the explicit
evaluation of $(I_i)_A$ at the particle positions.
The former completes the analytic 2PN metric, while
the latter completes the analytic 2PN equations of motion.
Both tasks are addressed in the present work.

\subsection{Analytic strategy and main results}

The non-closed contribution to the scalar potential
at a field point $\xv$ away from the particles is
\begin{equation}
 \begin{aligned}
 \widehat X_{\mathrm{nc}}(\xv)
 ={}&\frac{G^3}{4\pi}
 \sumtrip m_Bm_Cm_D
 \Pf\!\int_{\mathbb R^3}
 \frac{\dd^3x'}{|\xv-\xp|}
 \\
 &\times(\partial_B)_i(\partial_C)_j
 \ln(r'_B+r'_C+r_{BC})
 (\partial_D)_i(\partial_D)_j\frac1{r'_D}.
 \end{aligned}
 \label{eq:X-integral}
\end{equation}
The distributional and finite-part prescriptions
follow those of Paper I.

The key to evaluating Eq.~\eqref{eq:X-integral}
is to relate it, through distributional integration
by parts, to the four-point integral $I_{ab;cd}^{\ln}$
evaluated by Heinze, Sch\"afer, and
Br\"ugmann~\cite{Heinze2026b}.
In our notation, this integral [Eq.~(11) of
Ref.~\cite{Heinze2026b}] becomes
\begin{equation}
 \begin{aligned}
 \Ic{B}{C}{\xv}{D}
 ={}&\int_{\mathbb R^3}\dd^3x'\,
 \left[(\partial_B)_i(\partial_C)_j
 \ln(r'_B+r'_C+r_{BC})\right]
 \\
 &\times
 \left(\partial_i\frac1{|\xv-\xp|}\right)
 \left((\partial_D)_j\frac1{r'_D}\right),
 \end{aligned}
 \label{eq:four-point-kernel-intro}
\end{equation}
with the center identification
\begin{equation*}
 (\bm x_a,\bm x_b,\bm x_c,\bm x_d)
 =(\zv B,\zv C,\xv,\zv D),
\end{equation*}
and their integration variable $\bm x$ replaced by $\xp$.
Its closed form is given by Eq.~(12) of
Ref.~\cite{Heinze2026b}.

We present our main results below and give their
derivations in Secs.~\ref{sec:setup} and \ref{sec:particle}.

\paragraph{Fully analytic 2PN metric.}

The closed-form expression for the remaining scalar
potential contribution is
\begin{equation}
 \begin{aligned}
 \widehat X_{\mathrm{nc}}(\xv)
 ={}&G^3\sumtrip m_Bm_Cm_D
 \Bigg[-\frac{\Ic{B}{C}{\xv}{D}}{4\pi}+\frac12\mathcal L_{BCD}(\xv)\\
 &\qquad+\frac1{12r_Br_Cr_D}-\frac1{4r_Br_{BC}r_{BD}}\Bigg].
 \end{aligned}
 \label{eq:X-closed}
\end{equation}
The explicit analytic expressions for the four-point
function $\Ic{B}{C}{\xv}{D}$ and the logarithmic
correction $\mathcal L_{BCD}(\xv)$ are given in
Eqs.~\eqref{eq:four-point-closed}
and \eqref{eq:log-distance-closed}, respectively.
The last two terms in Eq.~\eqref{eq:X-closed} are
valid in this form only under the complete ordered sum.

The corresponding metric contribution is
\begin{equation}
 \delta g_{00}^{\mathrm{nc}}(\xv)
 =\frac{8}{c^6}\widehat X_{\mathrm{nc}}(\xv).
 \label{eq:g00-nc-analytic}
\end{equation}
Together with the known contributions from Paper I,
this result completes the analytic 2PN metric in
harmonic coordinates away from the particles.

\paragraph{Fully analytic 2PN equations of motion.}

Applying the field-point differentiation and Hadamard
finite-part prescription of
Eq.~\eqref{eq:I-metric-gradient} to the closed-form
potential yields
\begin{equation}
 (I_i)_A
 =G^3\sumtrip m_Bm_Cm_D\,
 \mathscr A_{A|BCD}^i.
 \label{eq:main-result}
\end{equation}
The vector kernels $\mathscr A_{A|BCD}^i$ are given
explicitly in terms of the particle configuration in
Sec.~\ref{sec:particle} for the four mutually exclusive cases
$A\notin\{B,C,D\}$, $A=B$, $A=C$, and $A=D$.

Consequently, the complete conservative equations of
motion through 2PN order in harmonic coordinates are
\begin{equation}
 \frac{\dd v_A^i}{\dd t}
 =(a_A^{\mathrm N})^i+\frac{1}{c^2}(a_A^{\mathrm{1PN}})^i
 +\frac{1}{c^4}(a_A^{\mathrm{2PN,cl}})^i
 +\frac{4G^3}{c^4}\sumtrip m_Bm_Cm_D\,\mathscr A_{A|BCD}^i+O(c^{-6}).
 \label{eq:eom-analytic}
\end{equation}
Thus both the 2PN metric and the equations of motion
are obtained in closed form, with no unevaluated
spatial integrals or finite-part operations.

\section{Analytic reduction of the non-closed potential contribution}\label{sec:setup}

We now derive the closed-form potential in
Eq.~\eqref{eq:X-closed} from its original integral representation,
Eq.~\eqref{eq:X-integral}, by distributional reduction and
analytic evaluation of the resulting terms.

\subsection{Distributional reduction to three contributions}
\label{sec:ibp}

In addition to the notation of Sec.~\ref{sec:notation}, we define
\begin{equation}
 \bm n_P=\frac{\xv-\zv P}{r_P},\qquad
 \bm n'_P=\frac{\xp-\zv P}{r'_P}.
 \label{eq:dist-def}
\end{equation}
For mutually distinct source labels $B,C,D$, define
\begin{equation}
 g_{BC}(\xp)=\ln(r'_B+r'_C+r_{BC}),
 \qquad K_{ij}^{BC}(\xp)=(\partial_B)_i(\partial_C)_j g_{BC}(\xp).
 \label{eq:kernel}
\end{equation}
At a field point $\xv$ away from all particle positions,
Eq.~\eqref{eq:X-integral} becomes
\begin{equation}
 \widehat X_{\mathrm{nc}}(\xv)
 =\frac{G^3}{4\pi}\sumtrip m_Bm_Cm_D\,J_{BCD}(\xv),
 \label{eq:X-J}
\end{equation}
where, for each fixed ordered triple,
\begin{equation}
 J_{BCD}(\xv)=\int_{\mathbb R^3}\dd^3x'\,
 \frac{K_{ij}^{BC}(\xp)}{|\xv-\xp|}
 (\partial_D)_i(\partial_D)_j\frac1{r'_D}.
 \label{eq:Jdef}
\end{equation}
The integral is understood distributionally at $\zv D$.
The second derivatives of $1/r'_D$ satisfy
\begin{equation}
 \begin{aligned}
 (\partial_D)_i(\partial_D)_j\frac1{r'_D}
 &=\partial'_i\partial'_j\frac1{r'_D}\\
 &=\Pf\frac{3n_D'{}^in_D'{}^j-\delta_{ij}}{(r'_D)^3}
 -\frac{4\pi}{3}\delta_{ij}\delta^{(3)}(\xp-\zv D),
 \end{aligned}
 \label{eq:distribution-hessian}
\end{equation}
where $\Pf$ denotes the spherical finite-part distribution.
Since the four centers are distinct,
$K_{ij}^{BC}(\xp)/|\xv-\xp|$ is smooth near $\zv D$.

To justify integration by parts, choose
$\chi_D\in C_c^\infty(\mathbb R^3)$ equal to one near
$\zv D$ and supported away from $\zv B$, $\zv C$, and $\xv$.
Pairing the local part with the distribution in
Eq.~\eqref{eq:distribution-hessian} and integrating the
outer part ordinarily, we obtain
\begin{equation}
 J_{BCD}(\xv)=-\int_{\mathbb R^3}\dd^3x'\,
 \left(\partial'_j\frac1{r'_D}\right)
 \partial'_i\!\left[
 \frac{K_{ij}^{BC}(\xp)}{|\xv-\xp|}\right].
 \label{eq:ibp-global}
\end{equation}
The vanishing boundary terms and the cancellation of
the cutoff derivatives are justified in Appendix~\ref{app:ibp}.

Expanding the derivative and using
$\partial'_i|\xv-\xp|^{-1}=-\partial_i|\xv-\xp|^{-1}$
and $\partial'_j(r'_D)^{-1}=-(\partial_D)_j(r'_D)^{-1}$,
we obtain
\begin{equation}
 J_{BCD}(\xv)=-\Ic{B}{C}{\xv}{D}
 -\int_{\mathbb R^3}\frac{\dd^3x'}{|\xv-\xp|}
 (\partial'_iK_{ij}^{BC})\,\partial'_j\frac1{r'_D}.
 \label{eq:Jdecomp}
\end{equation}
The first term is the four-point integral identified
in Eq.~\eqref{eq:four-point-kernel-intro}.

To evaluate the divergence of $K_{ij}^{BC}$, we use
the identities satisfied by the logarithmic kernel
away from $\zv B$ and $\zv C$~\cite{BlanchetFayePonsot1998}:
\begin{equation}
 \Delta_{\xp}g_{BC}=\frac1{r'_Br'_C},
 \qquad \Delta_Bg_{BC}=\frac1{r'_Br_{BC}},
 \qquad \Delta_Cg_{BC}=\frac1{r'_Cr_{BC}}.
 \label{eq:g-laplacians}
\end{equation}
The invariance of $g_{BC}$ under a simultaneous translation
of $\xp$, $\zv B$, and $\zv C$ gives
\begin{equation}
 \bnabla_{\xp}g_{BC}
 =-(\bnabla_B+\bnabla_C)g_{BC}.
 \label{eq:g-translation}
\end{equation}
Together, these identities imply
\begin{equation}
 \begin{aligned}
 (\bnabla_B\cdot\bnabla_C)g_{BC}
 & =\frac12(\Delta_{\xp}-\Delta_B-\Delta_C)g_{BC}\\
 & =\frac12\left(\frac1{r'_Br'_C}
 -\frac1{r_{BC}r'_B}-\frac1{r_{BC}r'_C}\right).
 \end{aligned}
 \label{eq:mixed-g}
\end{equation}
Consequently,
\begin{equation}
 \partial'_iK_{ij}^{BC}
 =-(\partial_C)_j\left[
 \Delta_Bg_{BC}+(\bnabla_B\cdot\bnabla_C)g_{BC}
 \right],
 \label{eq:K-divergence-step}
\end{equation}
so that
\begin{equation}
 \partial'_iK_{ij}^{BC}
 =-\frac12(\partial_C)_j\left[
 \frac1{r'_Br'_C}+\frac1{r_{BC}}
 \left(\frac1{r'_B}-\frac1{r'_C}\right)\right].
 \label{eq:K-divergence}
\end{equation}

Substituting this into Eq.~\eqref{eq:Jdecomp} and using
$\partial'_j(r'_D)^{-1}=-(\partial_D)_j(r'_D)^{-1}$
gives
\begin{align}
 J_{BCD}(\xv)={}&-\Ic{B}{C}{\xv}{D}\nonumber\\
 &-\frac12\int_{\mathbb R^3}\frac{\dd^3x'}{|\xv-\xp|}
 (\partial_C)_j\Biggl[
 \frac1{r'_Br'_C}+\frac1{r_{BC}}\left(\frac1{r'_B}-\frac1{r'_C}\right)
 \Biggr](\partial_D)_j\frac1{r'_D}.
 \label{eq:J-after-substitution}
\end{align}
To move the mixed derivatives outside the integral,
we introduce two auxiliary integrals,
\begin{equation}
 Q_{\xv BCD}
 =\int_{\mathbb R^3}
 \frac{\dd^3x'}{|\xv-\xp|r'_Br'_Cr'_D},
 \label{eq:Qdef}
\end{equation}
and
\begin{equation}
 \mathcal U_{BC;D}(\xv)
 =\int_{\mathbb R^3}\dd^3x'\,
 \frac{(r'_B)^{-1}-(r'_C)^{-1}}
 {|\xv-\xp|r'_D}.
 \label{eq:Udef}
\end{equation}
We first establish their convergence and justify
differentiation under the integral sign.

Both integrands satisfy the bounds
\begin{equation*}
 \begin{cases}
 O(\rho^{-1}), & \rho\to0,\\
 O(|\xp|^{-4}), & |\xp|\to\infty,
 \end{cases}
\end{equation*}
where $\rho$ denotes the distance to the corresponding
center. For $\mathcal U_{BC;D}$, the decay at infinity
follows from
$(r'_B)^{-1}-(r'_C)^{-1}=O(|\xp|^{-2})$.
Both auxiliary integrals therefore converge absolutely.

The required first and mixed derivatives with respect to
$\zv C$ and $\zv D$ act at most once on each $1/r$ factor.
The differentiated integrands satisfy
\begin{equation*}
 \begin{cases}
 O(\rho^{-2}), & \rho\to0,\\
 O(|\xp|^{-4}), & |\xp|\to\infty,
 \end{cases}
\end{equation*}
and are also absolutely integrable.

For sufficiently small variations of the particle positions,
the centers remain separated and the decay at infinity is
uniform. Local cutoffs isolate the moving singularities,
where the $1/r$ kernels and their first derivatives are
continuous under translations in local $L^1$, while the
other factors remain smooth. Together with the uniform
decay at infinity, these properties establish the continuity
of the differentiated integrands in $L^1(\mathbb R^3)$
with respect to the particle positions.

Along each particle-coordinate variation, the integrands
are smooth for almost every $\xp$. The fundamental theorem
of calculus then yields $L^1$ convergence of the
corresponding difference quotients to the respective
derivatives. This justifies differentiation under the
integral sign for both auxiliary integrals. In particular,
\begin{equation}
 (\bnabla_C\cdot\bnabla_D)Q_{\xv BCD}
 =\int_{\mathbb R^3}\frac{\dd^3x'}{|\xv-\xp|r'_B}
 \left(\bnabla_C\frac1{r'_C}\right)\!\cdot
 \left(\bnabla_D\frac1{r'_D}\right).
 \label{eq:Qmixed}
\end{equation}

We can thus move the mixed derivatives outside the
integral in Eq.~\eqref{eq:J-after-substitution}, obtaining
\begin{equation}
 \begin{aligned}
 J_{BCD}(\xv)={}&-\Ic{B}{C}{\xv}{D}
 -\frac12(\bnabla_C\cdot\bnabla_D)Q_{\xv BCD}\\
 &-\frac12(\bnabla_C\cdot\bnabla_D)
 \left[\frac{\mathcal U_{BC;D}(\xv)}{r_{BC}}\right],
 \end{aligned}
 \label{eq:J-auxiliary}
\end{equation}
where $\bnabla_C$ acts on both the smooth coefficient
$1/r_{BC}$ and $\mathcal U_{BC;D}$.

The last contribution can be further reduced by evaluating
$\mathcal U_{BC;D}$ directly. The two integrals obtained
by splitting $\mathcal U_{BC;D}$ diverge logarithmically
at infinity. Evaluating their difference using Green's
second identity with a common spherical cutoff $|\xp|<R$
and taking $R\to\infty$ (see Appendix~\ref{app:U-difference})
gives
\begin{equation}
 \mathcal U_{BC;D}(\xv)
 =-4\pi\ln
 \frac{r_B+r_D+r_{BD}}{r_C+r_D+r_{CD}}.
 \label{eq:Uresult}
\end{equation}

Substituting Eq.~\eqref{eq:Uresult} into
Eq.~\eqref{eq:J-auxiliary} gives
\begin{widetext}
\begin{equation}
 \begin{aligned}
 J_{BCD}(\xv)={}&-\Ic{B}{C}{\xv}{D}
 -\frac12(\bnabla_C\cdot\bnabla_D)Q_{\xv BCD}\\
 &+2\pi(\bnabla_C\cdot\bnabla_D)
 \left[\frac1{r_{BC}}\ln
 \frac{r_B+r_D+r_{BD}}{r_C+r_D+r_{CD}}\right].
 \end{aligned}
 \label{eq:Jfinal}
\end{equation}
\end{widetext}
This identity holds for each ordered source triple,
whereas the subsequent reduction of the $Q$ contribution
requires the complete ordered sum.

\subsection{Closed-form evaluation of the reduced terms}
\label{sec:reduction}

We now evaluate the four-point integral and the logarithmic
correction in Eq.~\eqref{eq:Jfinal}, and reduce the remaining
$Q$ contribution under the complete ordered source sum.

\paragraph{Four-point integral.}

Using Eqs.~(12)--(16) of Ref.~\cite{Heinze2026b} with the
center identification in Sec.~\ref{sec:eom}, we express
$\Ic{B}{C}{\xv}{D}$ in our notation. Define
\begin{align}
 \bm N_{BCD}&=(\zv B-\zv C)\times(\zv B-\zv D),
 \qquad \tau=(\xv-\zv B)\cdot\bm N_{BCD},
 \label{eq:geom-normal}\\
 \mathfrak D&=\frac12\Big\{
 r_{BC}(r_D+r_B+r_{BD})(r_D+r_C+r_{CD})\nonumber\\
 &\quad+r_D(r_{BC}+r_B+r_C)(r_{BC}+r_{BD}+r_{CD})\nonumber\\
 &\quad+(r_B+r_{BD}+r_C+r_{CD})
 (r_Br_{CD}+r_{BD}r_C-r_{BC}r_D)\Big\}.
 \label{eq:geom-D}
\end{align}
As noted in Ref.~\cite{Heinze2026b}, $\mathfrak D>0$
for mutually distinct centers.
The unsigned volume factor in that reference is $|\tau|$.
By the oddness of the arctangent,
\begin{equation*}
 |\tau|\arctan\!\left(\frac{|\tau|}{\mathfrak D}\right)
 =\tau\arctan\!\left(\frac{\tau}{\mathfrak D}\right).
\end{equation*}
The latter expression is smooth even at $\tau=0$.

To state the closed form of $\Ic{B}{C}{\xv}{D}$, introduce three
explicit functions of the six separations:
\begin{align}
\mathcal P={}&(r_B+r_{BD}+r_C+r_{CD})(2r_Br_{CD}+2r_{BD}r_C-r_{BC}r_D)\nonumber\\
 &-(r_{BD}+r_C-r_B-r_{CD})(r_{BD}^2+r_C^2-r_B^2-r_{CD}^2),
\label{eq:P-analytic}\\[1mm]
\mathcal R={}&\frac{r_{BC}}{r_{BC}+r_B+r_C}
 -\frac{r_{BD}+r_{CD}}{r_{BC}+r_{BD}+r_{CD}}
 +\frac{r_D}{r_D+r_B+r_{BD}}+\frac{r_D}{r_D+r_C+r_{CD}}-1\nonumber\\
 &+\frac{r_{BC}r_D(r_{BC}r_D+r_{BD}r_C)}
 {r_{BD}r_C(r_{BC}r_D+r_Br_{CD}+r_{BD}r_C)},
\label{eq:R-analytic}\\[1mm]
\mathcal T={}&2(r_{BC}+r_D)+\frac{r_{BC}r_D}{r_{BD}r_C}
 (r_{BC}+r_D+2r_{BD}+2r_C+r_B+r_{CD}).
\label{eq:T-analytic}
\end{align}
The closed-form value of this integral is
\begin{equation}
 \Ic{B}{C}{\xv}{D}=
 \frac{\pi}{r_{BC}^3r_D^3}
 \left[\mathcal P+2\mathfrak D\mathcal R-r_{BC}r_D\mathcal T
 -4\tau\arctan\!\left(\frac{\tau}{\mathfrak D}\right)\right].
 \label{eq:four-point-closed}
\end{equation}

\paragraph{Logarithmic correction.}

For the logarithmic correction in Eq.~\eqref{eq:Jfinal}, define
\begin{equation}
 \mathcal L_{BCD}(\xv)
 =(\bnabla_C\cdot\bnabla_D)
 \left[\frac1{r_{BC}}\ln
 \frac{r_B+r_D+r_{BD}}{r_C+r_D+r_{CD}}\right].
 \label{eq:LBCD}
\end{equation}
Since $r_{BC}$ is independent of $\zv D$ and
$\ln(r_B+r_D+r_{BD})$ is independent of $\zv C$,
the product rule and Eq.~\eqref{eq:mixed-g} give
\begin{equation}
\begin{aligned}
 \mathcal L_{BCD}={}&\frac{\bm n_{BC}}{r_{BC}^{2}}\cdot
 \left[\frac{\bm n_{DB}-\bm n_D}{r_B+r_D+r_{BD}}
 -\frac{\bm n_{DC}-\bm n_D}{r_C+r_D+r_{CD}}\right]\\
 &-\frac1{2r_{BC}}\left[\frac1{r_Cr_D}
 -\frac1{r_{CD}r_C}-\frac1{r_{CD}r_D}\right].
\end{aligned}
\label{eq:log-vector-closed}
\end{equation}
Eliminating the scalar products by the Euclidean cosine law gives
an explicit function of the six center separations:
\begin{widetext}
\begin{equation}
\begin{aligned}
 \mathcal L_{BCD}(\xv)={}&\frac1{2r_{BC}^3}
 \Bigg\{\frac{\dfrac{r_{CD}^2-r_{BC}^2-r_{BD}^2}{r_{BD}}
 +\dfrac{r_B^2+r_{CD}^2-r_{BD}^2-r_C^2}{r_D}}
 {r_B+r_D+r_{BD}}\\
 &\quad-\frac{\dfrac{r_{BC}^2+r_{CD}^2-r_{BD}^2}{r_{CD}}
 +\dfrac{r_B^2+r_{CD}^2-r_{BD}^2-r_C^2}{r_D}}
 {r_C+r_D+r_{CD}}\Bigg\}\\
 &-\frac1{2r_{BC}}\left[\frac1{r_Cr_D}
 -\frac1{r_{CD}r_C}-\frac1{r_{CD}r_D}\right].
\end{aligned}
\label{eq:log-distance-closed}
\end{equation}
\end{widetext}

\paragraph{Ordered-sum reduction of the $Q$ contribution.}

The $Q$ contribution can be evaluated without obtaining
a closed form for $Q_{\xv BCD}$ itself. The key is to
combine its translation invariance with the symmetry
of the complete ordered source sum.

First, $Q_{\xv BCD}$ is smooth on the domain of distinct
centers. Local cutoffs isolate each singularity, and
translating the local integration variable to its center
leaves a fixed, locally integrable $1/r$ kernel multiplying
smooth factors. In a sufficiently small neighborhood of
the configuration, these factors and their derivatives
are uniformly bounded and supported in a fixed compact
set. Away from the centers, differentiation is controlled
by uniform integrable bounds at infinity.

The integral $Q_{\xv BCD}$ is symmetric under permutations
of $B,C,D$ and invariant under a simultaneous translation
of all four centers. Differentiating the latter invariance gives
\begin{equation}
 (\bnabla_{\xv}+\bnabla_B+\bnabla_C+\bnabla_D)
 Q_{\xv BCD}=0.
 \label{eq:Qtrans1}
\end{equation}
Since the coordinate derivatives commute,
$\Delta_{\xv}Q_{\xv BCD}
=(\bnabla_B+\bnabla_C+\bnabla_D)^2Q_{\xv BCD}$,
and hence
\begin{equation}
\begin{aligned}
 &(\Delta_{\xv}-\Delta_B-\Delta_C-\Delta_D)Q_{\xv BCD}
 \\
 &\quad=2(\bnabla_B\cdot\bnabla_C
 +\bnabla_B\cdot\bnabla_D
 +\bnabla_C\cdot\bnabla_D)Q_{\xv BCD}.
\end{aligned}
 \label{eq:Qtrans2}
\end{equation}

Although the three mixed contractions need not be equal
for a fixed source triple, they give equal contributions
under the complete ordered sum, since both the summation
domain and the mass factor $m_Bm_Cm_D$ are invariant under
relabeling. Consequently,
\begin{widetext}
\begin{equation}
 \begin{aligned}
 &\sumtrip m_Bm_Cm_D(\bnabla_C\cdot\bnabla_D)Q_{\xv BCD}\\
 &\qquad=\frac16\sumtrip m_Bm_Cm_D
 (\Delta_{\xv}-\Delta_B-\Delta_C-\Delta_D)Q_{\xv BCD}.
 \end{aligned}
 \label{eq:Qsum}
\end{equation}
\end{widetext}

The remaining task is therefore to evaluate the four
Laplacians. Using the distributional identity
$\Delta(1/r)=-4\pi\delta^{(3)}$
and the local pairings detailed in
Appendix~\ref{app:Q-laplacians}, we obtain
\begin{equation}
 \begin{aligned}
 \Delta_{\xv}Q_{\xv BCD}&=-\frac{4\pi}{r_Br_Cr_D},
 &\qquad \Delta_BQ_{\xv BCD}&=-\frac{4\pi}{r_Br_{BC}r_{BD}},\\
 \Delta_CQ_{\xv BCD}&=-\frac{4\pi}{r_Cr_{BC}r_{CD}},
 &\qquad \Delta_DQ_{\xv BCD}&=-\frac{4\pi}{r_Dr_{BD}r_{CD}}.
 \end{aligned}
 \label{eq:Qlap}
\end{equation}

Substituting these identities into Eq.~\eqref{eq:Qsum}
and again using the permutation symmetry of the ordered
sum yields
\begin{widetext}
\begin{align}
 &-\frac{G^3}{8\pi}\sumtrip m_Bm_Cm_D
 (\bnabla_C\cdot\bnabla_D)Q_{\xv BCD}
 \nonumber\\
 &\qquad=G^3\sumtrip m_Bm_Cm_D
 \left[\frac1{12r_Br_Cr_D}-\frac1{4r_Br_{BC}r_{BD}}\right].
 \label{eq:Qcontrib}
\end{align}
\end{widetext}

Substituting Eq.~\eqref{eq:Jfinal} into Eq.~\eqref{eq:X-J}
and using Eqs.~\eqref{eq:four-point-closed},
\eqref{eq:log-distance-closed}, and \eqref{eq:Qcontrib}
gives the closed-form potential in Eq.~\eqref{eq:X-closed}.
In Sec.~\ref{sec:particle}, we derive the corresponding
particle accelerations from this potential.

\section{The remaining 2PN acceleration in closed form}\label{sec:particle}

\subsection{Field-point differentiation and Hadamard finite-part evaluation}

In Sec.~\ref{sec:setup}, we obtained the closed-form scalar potential
$\widehat X_{\mathrm{nc}}(\xv)$ away from the particles.
Following Paper I, its contribution to the 2PN acceleration is
obtained by differentiating with respect to the independent field
point before taking the Hadamard finite part at particle $A$:
\begin{equation}
 (I_i)_A=\frac1{4\pi}\int_{S^2}\dd\Omega_{\bm n}\,
 \left[\partial_i\widehat X_{\mathrm{nc}}
 (\zv A+\rho\bm n)\right]_{\rho^0}.
 \label{eq:particle-FP}
\end{equation}
Here $[\cdot]_{\rho^0}$ denotes the coefficient independent of
$\rho$ in the expansion as $\rho\to0^+$.

Substituting Eq.~\eqref{eq:X-closed} and differentiating the
reduced $Q$ contribution explicitly yields
\begin{widetext}
\begin{equation}
 \begin{aligned}
 (I_i)_A={}&G^3\sumtrip m_Bm_Cm_D\,
 \operatorname{FP}_{\xv\to\zv A}\Bigg\{
 -\frac{1}{4\pi}\partial_i\Ic{B}{C}{\xv}{D}
 +\frac12\partial_i\mathcal L_{BCD}(\xv)\\
 &\qquad-\frac{1}{12r_Br_Cr_D}
 \left(\frac{n_B^i}{r_B}+\frac{n_C^i}{r_C}
 +\frac{n_D^i}{r_D}\right)
 +\frac{n_B^i}{4r_B^2r_{BC}r_{BD}}\Bigg\}.
 \end{aligned}
 \label{eq:acceleration-direct-FP}
\end{equation}
\end{widetext}
The closed-form functions $\Ic{B}{C}{\xv}{D}$ and
$\mathcal L_{BCD}(\xv)$ are defined in Sec.~\ref{sec:setup};
their field-point derivatives and finite parts remain to be
evaluated. Since the reduction of the $Q$ contribution in
Eq.~\eqref{eq:X-closed} holds only under the complete ordered
source sum, that sum is retained here.

To evaluate the finite part, we use a local Laurent expansion.
The distances to particles other than $A$ are analytic in
$\rho$ near $\rho=0$, with smooth angular dependence and a
common radius of convergence, while $r_A=\rho$ if $A$ is a
source label. Moreover, $\mathfrak D$ has a strictly positive
limit. After extracting the possible inverse powers of $\rho$,
the remaining factors are analytic near $\rho=0$. The closed-form
expressions therefore admit termwise differentiable Laurent
expansions without logarithmic terms.
For any such term $F$,
\begin{equation}
 F(\zv A+\rho\bm n)
 =\sum_{p=p_0}^{\infty}\rho^pF_p(\bm n),
 \qquad \rho>0,
 \label{eq:Laurent-particle}
\end{equation}
differentiation gives
\begin{equation}
 \partial_i[\rho^pF_p(\bm n)]
 =\rho^{p-1}\bigl[pn^iF_p+(\nabla_{S^2}F_p)^i\bigr].
 \label{eq:Laurent-derivative}
\end{equation}
Only $F_1$ contributes at order $\rho^0$.
Integration by parts on the unit sphere then yields
\begin{equation}
 \operatorname{FP}_{\xv\to\zv A}[\partial_iF]
 =\frac3{4\pi}\int_{S^2}n^iF_1(\bm n)\,\dd\Omega_{\bm n}.
 \label{eq:FP-one-rule}
\end{equation}

We apply this rule to the closed-form potential, combining
apparent singularities before expansion.
We evaluate the angular averages separately for
$A\notin\{B,C,D\}$, $A=B$, $A=C$, and $A=D$,
then assemble the results into explicit vector kernels.

\subsection{Explicit acceleration kernels and ordered-sum assembly}

The kernels below are the evaluated and algebraically
rearranged form of Eq.~\eqref{eq:acceleration-direct-FP},
\begin{equation}
 \begin{aligned}
 (I_i)_A
 &=\operatorname{FP}_{\xv\to\zv A}
   [\partial_i\widehat X_{\mathrm{nc}}(\xv)]\\
 &=G^3\sumtrip m_Bm_Cm_D\,\mathscr A_{A|BCD}^i.
 \end{aligned}
 \label{eq:direct-to-kernels}
\end{equation}
The second form follows from the first after evaluating the
field-point derivatives and finite parts and collecting the
full ordered sum into vector kernels.

For each ordered triple of distinct source labels $(B,C,D)$, select
the kernel according to the target label $A$:
\begin{subequations}\label{eq:four-kernels}
\begin{align}
 \mathscr A_{A|BCD}^i={}&\gamma_Bn_{AB}^i+\gamma_Cn_{AC}^i
 +\gamma_Dn_{AD}^i+\gamma_\perp N_{BCD}^i,
 && A\notin\{B,C,D\},\label{eq:kernel-distinct}\\[1mm]
 \mathscr A_{B|BCD}^i={}&\alpha_Bn_{BC}^i+\beta_Bn_{BD}^i,
 &&A=B,\label{eq:kernel-B}\\[1mm]
 \mathscr A_{C|BCD}^i={}&\alpha_Cn_{CB}^i+\beta_Cn_{CD}^i,
 &&A=C,\label{eq:kernel-C}\\[1mm]
 \mathscr A_{D|BCD}^i={}&\alpha_Dn_{DB}^i+\beta_Dn_{DC}^i,
 &&A=D.\label{eq:kernel-D}
\end{align}
\end{subequations}

\par\smallskip
\noindent\textbf{Four distinct centers ($A\notin\{B,C,D\}$).}\par
\smallskip
\noindent\textit{Step 1: geometric inputs.}\quad
At $\xv=\zv A$, use the abbreviations
\begin{equation}
 r_B=r_{AB},\quad r_C=r_{AC},\quad r_D=r_{AD},
 \qquad \tau=(\zv A-\zv B)\cdot\bm N_{BCD}.
 \label{eq:distinct-shorthand}
\end{equation}

Construct the six distances and $\bm N_{BCD}$ from
Eq.~\eqref{eq:geom-normal}, then evaluate $\mathfrak D$, $\mathcal P$,
$\mathcal R$, and $\mathcal T$ using
Eqs.~\eqref{eq:geom-D}--\eqref{eq:T-analytic}.
$\bm N_{BCD}$ is an unnormalized cross product and must be used as such.

\noindent\textit{Step 2: distance derivatives.}\quad
Treating the three source separations as fixed and
$r_B$, $r_C$, and $r_D$ as independent scalar variables,
we define
\begin{equation*}
 \begin{aligned}
 P_P&=\frac{\partial\mathcal P}{\partial r_P},
 &D_P&=\frac{\partial\mathfrak D}{\partial r_P},\\
 R_P&=\frac{\partial\mathcal R}{\partial r_P},
 &T_P&=\frac{\partial\mathcal T}{\partial r_P},
 \end{aligned}
\end{equation*}
where $P\in\{B,C,D\}$.
Their explicit expressions are

\begin{align}
P_B={}&2r_Br_{CD}+2r_{BD}r_C-r_{BC}r_D
 +2r_{CD}(r_B+r_C+r_{BD}+r_{CD})\notag\\
 &+r_{BD}^2+r_C^2-r_B^2-r_{CD}^2+2r_B(r_{BD}+r_C-r_B-r_{CD}),\\[1.5mm]
P_C={}&2r_Br_{CD}+2r_{BD}r_C-r_{BC}r_D
 +2r_{BD}(r_B+r_C+r_{BD}+r_{CD})\notag\\
 &-r_{BD}^2-r_C^2+r_B^2+r_{CD}^2-2r_C(r_{BD}+r_C-r_B-r_{CD}),\\[1.5mm]
P_D={}&-r_{BC}(r_B+r_C+r_{BD}+r_{CD}),
\end{align}
\begin{align}
D_B={}&r_{CD}r_B
 +\frac12(r_{BC}+r_{BD}+r_{CD})(r_D+r_C+r_{CD}),\\[1.5mm]
D_C={}&r_{BD}r_C
 +\frac12(r_{BC}+r_{BD}+r_{CD})(r_D+r_B+r_{BD}),\\[1.5mm]
D_D={}&r_{BC}r_D
 +\frac12(r_{BC}+r_{BD}+r_{CD})(r_{BC}+r_B+r_C),
\end{align}
\begin{align}
R_B={}&-\frac{r_{BC}}{(r_{BC}+r_B+r_C)^2}
-\frac{r_D}{(r_D+r_B+r_{BD})^2}\notag\\
&-\frac{r_{BC}r_{CD}r_D(r_{BC}r_D+r_{BD}r_C)}
{r_{BD}r_C(r_{BC}r_D+r_Br_{CD}+r_{BD}r_C)^2},\\[2mm]
R_C={}&-\frac{r_{BC}}{(r_{BC}+r_B+r_C)^2}
-\frac{r_D}{(r_D+r_C+r_{CD})^2}\notag\\
&-\frac{r_{BC}r_D}{r_{BD}r_C^2}
\frac{(r_{BC}r_D+r_{BD}r_C)^2+r_{BC}r_Dr_Br_{CD}}
{(r_{BC}r_D+r_Br_{CD}+r_{BD}r_C)^2},\\[2mm]
R_D={}&\frac{r_B+r_{BD}}{(r_D+r_B+r_{BD})^2}
+\frac{r_C+r_{CD}}{(r_D+r_C+r_{CD})^2}\notag\\
 &+\frac{r_{BC}}{r_{BD}r_C}
 \frac{(r_{BC}r_D+r_{BD}r_C)^2
+r_Br_{CD}(2r_{BC}r_D+r_{BD}r_C)}
{(r_{BC}r_D+r_Br_{CD}+r_{BD}r_C)^2},
\end{align}
\begin{align}
T_B={}&\frac{r_{BC}r_D}{r_{BD}r_C},\\[2mm]
T_C={}&-\frac{r_{BC}r_D}{r_{BD}r_C^2}
(r_{BC}+r_D+2r_{BD}+r_B+r_{CD}),\\[2mm]
T_D={}&2+\frac{r_{BC}}{r_{BD}r_C}
 (r_{BC}+2r_D+2r_{BD}+2r_C+r_B+r_{CD}).
\end{align}

\noindent\textit{Step 3: logarithmic-correction derivatives.}\quad
For the logarithmic correction, define
\begin{equation*}
 \ell_P=\frac{\partial\mathcal L_{BCD}}{\partial r_P},
 \qquad P\in\{B,C,D\}.
\end{equation*}
Introducing
\begin{equation}
q_{\rm log}=r_B^2+r_{CD}^2-r_{BD}^2-r_C^2.
\end{equation}
we obtain
\begin{align}
\ell_B={}&\frac{1}{2r_{BC}^3}\Biggl\{
\frac{2r_B}{r_D}
\left[\frac1{r_B+r_D+r_{BD}}
-\frac1{r_C+r_D+r_{CD}}\right]\notag\\
&-\frac{(r_{CD}^2-r_{BC}^2-r_{BD}^2)/r_{BD}+q_{\rm log}/r_D}
{(r_B+r_D+r_{BD})^2}\Biggr\},
\end{align}
\begin{align}
\ell_C={}&\frac{1}{2r_{BC}^3}\Biggl\{
-\frac{2r_C}{r_D}
\left[\frac1{r_B+r_D+r_{BD}}
-\frac1{r_C+r_D+r_{CD}}\right]\notag\\
 &+\frac{(r_{BC}^2+r_{CD}^2-r_{BD}^2)/r_{CD}+q_{\rm log}/r_D}
 {(r_C+r_D+r_{CD})^2}\Biggr\}
 +\frac{1}{2r_{BC}r_C^2}\left(\frac1{r_D}-\frac1{r_{CD}}\right),
\end{align}
\begin{align}
\ell_D={}&\frac{1}{2r_{BC}^3}\Biggl\{
\frac{q_{\rm log}}{r_D^2}
\left[\frac1{r_C+r_D+r_{CD}}
 -\frac1{r_B+r_D+r_{BD}}\right]\notag\\*
 &-\frac{(r_{CD}^2-r_{BC}^2-r_{BD}^2)/r_{BD}+q_{\rm log}/r_D}
 {(r_B+r_D+r_{BD})^2}\notag\\*
 &+\frac{(r_{BC}^2+r_{CD}^2-r_{BD}^2)/r_{CD}+q_{\rm log}/r_D}
 {(r_C+r_D+r_{CD})^2}\Biggr\}
 +\frac{1}{2r_{BC}r_D^2}\left(\frac1{r_C}-\frac1{r_{CD}}\right).
\end{align}

\noindent\textit{Step 4: scalar coefficients and vector assembly.}\quad
With these quantities in hand, the coefficient along the unnormalized
oriented-normal vector is
\begin{equation}
 \gamma_\perp=\frac1{r_{BC}^3r_D^3}
 \left[\arctan\!\left(\frac\tau{\mathfrak D}\right)
 +\frac{\tau\mathfrak D}{\mathfrak D^2+\tau^2}\right].
 \label{eq:gamma-perp}
\end{equation}
The coefficients along the three particle directions are
\begin{equation}
\begin{aligned}
 \gamma_P={}&-\frac1{4r_{BC}^3r_D^3}\Bigg\{
 P_P+\left(2\mathcal R
 +\frac{4\tau^2}{\mathfrak D^2+\tau^2}\right)D_P
 +2\mathfrak D R_P\\
 &\quad-r_{BC}r_DT_P
 -\delta_{PD}\left[r_{BC}\mathcal T
 +\frac3{r_D}\left(\mathcal P+2\mathfrak D\mathcal R
 -r_{BC}r_D\mathcal T
 -4\tau\arctan\!\frac\tau{\mathfrak D}\right)\right]\Bigg\}\\
 &+\frac12\ell_P-\frac1{12r_Br_Cr_Dr_P}
 +\delta_{PB}\frac1{4r_{BC}r_{BD}r_B^2},
 \qquad P\in\{B,C,D\}.
\end{aligned}
\label{eq:gamma-P}
\end{equation}

\par\smallskip
\noindent\textbf{Field-point coincidence
($A=B$, $A=C$, or $A=D$).}\par
\smallskip

For these cases, we expand the closed-form potential about
$\xv=\zv A$ and extract the coefficient of $\rho$.
The angular averages are then evaluated using
Eq.~\eqref{eq:FP-one-rule}.
In particular, for $A=D$, the factor $r_D^{-3}=\rho^{-3}$
requires the numerator of the four-point integral to be
expanded through order $\rho^4$.
The resulting coefficients are given below.

\noindent\textit{Case $A=B$.}\par\smallskip
\begin{align}
\alpha_B={}&\frac{1}{4 r_{BC}^{3} r_{BD}^{3} r_{CD} \bigl(r_{BC} + r_{BD} + r_{CD}\bigr)}\notag\\
&\times\Bigl[ 3 r_{BC}^{3} r_{CD} + r_{BC}^{2} r_{BD} r_{CD} + r_{BC}^{2} r_{CD}^{2} + 3 r_{BC} r_{BD}^{2} r_{CD} - 3 r_{BC} r_{CD}^{3}\notag\\
&\quad - 2 r_{BD}^{4} - r_{BD}^{3} r_{CD} + 3 r_{BD}^{2} r_{CD}^{2} + r_{BD} r_{CD}^{3} - r_{CD}^{4}\Bigr].
\end{align}

\begin{align}
\beta_B={}&-\frac{1}{4 r_{BC}^{3} r_{BD}^{4} r_{CD} \bigl(r_{BC} + r_{BD} + r_{CD}\bigr)}\notag\\
&\times\Bigl[ 3 r_{BC}^{4} r_{CD} + r_{BC}^{3} r_{BD}^{2} + 3 r_{BC}^{3} r_{BD} r_{CD} + r_{BC}^{2} r_{BD}^{3} + 5 r_{BC}^{2} r_{BD}^{2} r_{CD} - r_{BC}^{2} r_{BD} r_{CD}^{2}\notag\\*
&\quad - 6 r_{BC}^{2} r_{CD}^{3} - r_{BC} r_{BD}^{4} + 2 r_{BC} r_{BD}^{3} r_{CD} - 3 r_{BC} r_{BD} r_{CD}^{3} + r_{BD}^{5}\notag\\*
&\quad + 3 r_{BD}^{4} r_{CD} - 2 r_{BD}^{3} r_{CD}^{2} - 6 r_{BD}^{2} r_{CD}^{3} + r_{BD} r_{CD}^{4} + 3 r_{CD}^{5}\Bigr].
\end{align}
\noindent\textit{Case $A=C$.}\par\smallskip
\begin{align}
\alpha_C={}&\frac{1}{16 r_{BC}^{3} r_{BD} r_{CD}^{3} \bigl(r_{BC} + r_{BD} + r_{CD}\bigr)}\notag\\
&\times\Bigl[ 12 r_{BC}^{3} r_{BD} - r_{BC}^{3} r_{CD} + 4 r_{BC}^{2} r_{BD}^{2} + 3 r_{BC}^{2} r_{BD} r_{CD} - r_{BC}^{2} r_{CD}^{2}\notag\\*
&\quad - 12 r_{BC} r_{BD}^{3} - 5 r_{BC} r_{BD}^{2} r_{CD} + 12 r_{BC} r_{BD} r_{CD}^{2} + 9 r_{BC} r_{CD}^{3} - 4 r_{BD}^{4}\notag\\*
&\quad - r_{BD}^{3} r_{CD} + 7 r_{BD}^{2} r_{CD}^{2} + 5 r_{BD} r_{CD}^{3} + r_{CD}^{4}\Bigr].
\end{align}

\begin{align}
\beta_C={}&-\frac{1}{16 r_{BC}^{3} r_{BD} r_{CD}^{4} \bigl(r_{BC} + r_{BD} + r_{CD}\bigr)}\notag\\
&\times\Bigl[ 12 r_{BC}^{4} r_{BD} - 3 r_{BC}^{4} r_{CD} + 9 r_{BC}^{3} r_{BD} r_{CD} + r_{BC}^{3} r_{CD}^{2} - 24 r_{BC}^{2} r_{BD}^{3} + 3 r_{BC}^{2} r_{BD}^{2} r_{CD}\notag\\*
&\quad + 20 r_{BC}^{2} r_{BD} r_{CD}^{2} + 3 r_{BC}^{2} r_{CD}^{3} - 5 r_{BC} r_{BD}^{3} r_{CD} + 7 r_{BC} r_{BD}^{2} r_{CD}^{2} + 7 r_{BC} r_{BD} r_{CD}^{3} - 5 r_{BC} r_{CD}^{4}\notag\\*
&\quad + 12 r_{BD}^{5} + 4 r_{BD}^{4} r_{CD} - 24 r_{BD}^{3} r_{CD}^{2} - 8 r_{BD}^{2} r_{CD}^{3} + 12 r_{BD} r_{CD}^{4} + 4 r_{CD}^{5}\Bigr].
\end{align}

\Needspace{6\baselineskip}
\noindent\textit{Case $A=D$.}\par\smallskip
\begin{align}
 \alpha_D={}&-\frac1{32r_{BC}^3r_{BD}^3r_{CD}^2}
 \Bigl[r_{BC}^4+2r_{BC}^2r_{BD}^2-10r_{BC}^2r_{CD}^2
 -3r_{BD}^4+2r_{BD}^2r_{CD}^2+r_{CD}^4\Bigr],
 \label{eq:alpha-D}\\
 \beta_D={}&-\frac1{32r_{BC}^3r_{BD}^2r_{CD}^3}
 \Bigl[5r_{BC}^4+2r_{BC}^2r_{BD}^2-2r_{BC}^2r_{CD}^2
 +r_{BD}^4+2r_{BD}^2r_{CD}^2-3r_{CD}^4\Bigr].
 \label{eq:beta-D}
\end{align}

\noindent\textit{Ordered-sum assembly.}\quad
For each target $A$, sum the selected kernel over all ordered triples
$(B,C,D)$ with $B\ne C$ and $D\ne B,C$, multiplying each term by
$m_Bm_Cm_D$. The ordered triples include all source permutations, and
the target may coincide with any source label. Multiplying the sum by
$G^3$ gives $(I_i)_A$, which is then inserted into
Eq.~\eqref{eq:eom-analytic} for the full 2PN acceleration.

\section{Numerical comparison}
\label{sec:validation}

We compare the analytic expression for the previously non-closed
acceleration contribution with numerical results obtained using
the spatial-integration algorithm of Paper I with its original
integration settings. For each target particle, we calculate
the relative vector difference
\begin{equation}
 \epsilon_A^{\rm nc}=
 \frac{\|\bm a_A^{\rm nc,ana}-\bm a_A^{\rm nc,num}\|}
 {\|\bm a_A^{\rm nc,num}\|}.
 \label{eq:random-comparison-error}
\end{equation}

\smallskip
\noindent\textbf{Sampling.} We use 175 three-body and 50 four-body
configurations. Positions are sampled isotropically and rescaled so
that the largest separation lies in $[0.8,1.2]\times10^{11}\,\mathrm m$;
each $Gm_A$ is drawn independently and log-uniformly from
$[0.5,2]\times10^{20}\,\mathrm{m^3\,s^{-2}}$.

\par\smallskip
\noindent\textbf{Geometric filters.} Here $r_{\min}$ and $r_{\max}$
are the smallest and largest pairwise separations, and
$\mathcal A_{\min}$ is the minimum area over all particle triples; for
four bodies, $\mathcal V$ is the tetrahedron volume. We require
$r_{\min}/r_{\max}\ge0.5$ and
$2\mathcal A_{\min}/r_{\max}^2\ge0.25$; four-body systems also satisfy
$6\mathcal V/r_{\max}^3\ge0.15$. These filters exclude close pairs,
nearly collinear triples, and nearly coplanar quadruples, for which
the spatial integration may be less reliable. They restrict only
the configurations sampled for the numerical comparison, not the
applicability of the analytic expressions.

\par\smallskip
\noindent\textbf{Three-body results.} For the 525 target vectors, the
median and 90th-percentile differences are $0.291\%$ and $0.879\%$;
91.05\% are below $1\%$, and the maximum is $5.12\%$.

\par
\begin{figure}[H]
 \centering
 \includegraphics[width=0.88\linewidth]
 {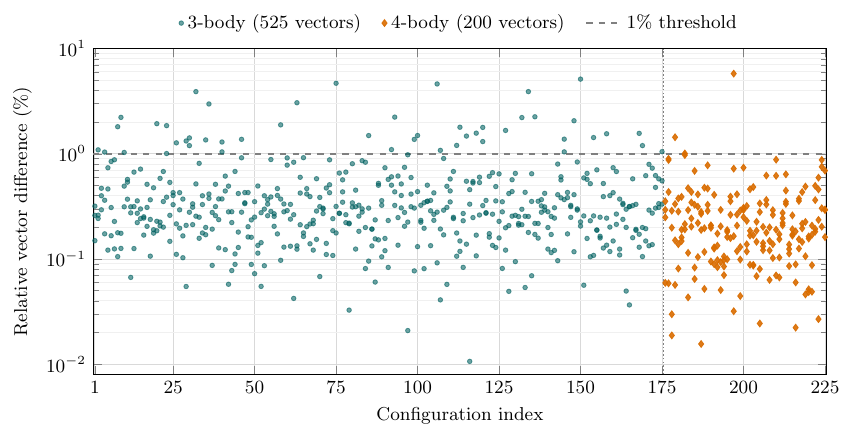}
 \caption{Relative vector differences by configuration. Each marker
 represents one target particle. The dotted line separates the three-body
 configurations (1--175) from the four-body configurations (176--225).
 The dashed line marks the $1\%$ threshold.}
 \label{fig:random-nc-points}
\end{figure}

\begin{figure}[H]
 \centering
 \includegraphics[width=0.88\linewidth]
 {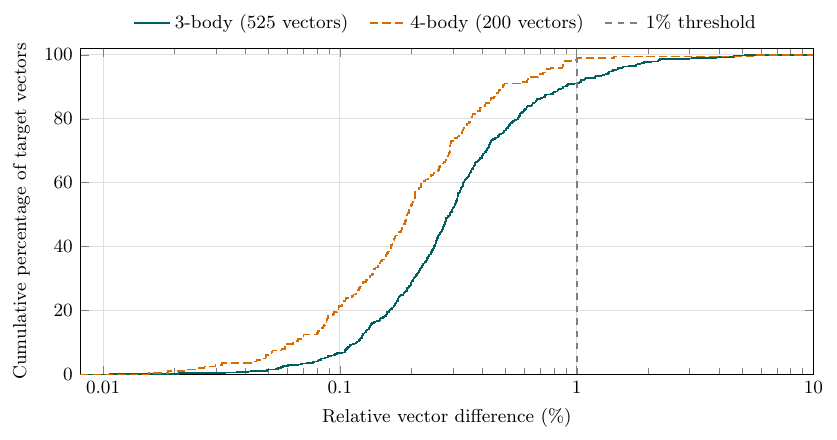}
 \caption{Empirical cumulative distribution functions of the
 relative vector difference. Each curve gives the percentage
 of target vectors in its group with differences not exceeding
 the value on the horizontal axis. The vertical dashed line
 marks the $1\%$ threshold.}
 \label{fig:random-nc-distribution}
\end{figure}

\smallskip
\noindent\textbf{Four-body results.} For the 200 target vectors, the
median and 90th-percentile differences are $0.192\%$ and $0.483\%$;
197 (98.5\%) are below $1\%$, and the maximum is $5.77\%$. All four
vectors are below $1\%$ in 47 of the 50 configurations. The full
distributions are shown in Figs.~\ref{fig:random-nc-points} and
\ref{fig:random-nc-distribution}.

\FloatBarrier

Overall, the analytic and numerical results agree at the
sub-percent level for most of the sampled target particles,
although a small fraction exhibit larger discrepancies.
The numerical integration scheme in Paper I was not yet
fully optimized for accuracy. In a separate test of a case
with a relatively large discrepancy, a refined numerical
integration scheme brought the numerical result substantially
closer to the analytic one. This suggests that numerical
integration errors contribute to at least some of the larger
discrepancies observed here.

\section{Conclusion and discussion}
\label{sec:conclusion}

We have obtained a closed-form expression for the
previously non-closed contribution to the scalar potential
$\widehat X$ in harmonic coordinates. Together with the
known potentials, this completes the analytic 2PN metric
at field points away from the particles. By differentiating
the resulting potential and evaluating its Hadamard finite
parts at the particle positions, we have also obtained
explicit expressions for the remaining 2PN acceleration
contribution. The complete equations of motion therefore
contain no unevaluated spatial integrals or finite-part
operations.

An important application of these results is the
construction of 2PN $N$-body ephemerides. Since all
acceleration contributions are now available in analytic
form, the equations of motion can be integrated numerically
without further spatial quadrature, substantially
simplifying their implementation for general 2PN
point-mass systems. The importance of such models is
expected to grow as the precision of Solar System
tracking observations continues to improve.

Current Solar System tracking experiments rely largely
on radio and microwave links, testing relativistic
parameters at the level of roughly 10 parts per million,
with further improvements toward one part per million
anticipated~\cite{Fienga2024}.
Interplanetary laser pulse ranging offers the potential
to improve the precision of tests of relativistic
parameters by three or more orders of
magnitude~\cite{Ni1996Lab,Ni1997ASTROD,DEGNAN2002551,
Appourchaux2009,Braxmaier2012}.
A two-way asynchronous laser transponder experiment
was successfully conducted with the MESSENGER spacecraft
at a distance of nearly 24 million
km~\cite{Smith2006LaserLink}, and a one-way laser uplink
from Earth to the Mars Global Surveyor spacecraft was
successfully demonstrated at a distance of approximately
80 million km~\cite{Abshire2006LaserMars}.
Millimeter-accuracy active laser ranging has also been
demonstrated in laboratory simulations of interplanetary
ranging~\cite{Chen2013LaserRanging}.

Achieving such observational precision is expected to
require the incorporation of 2PN effects into planetary
ephemerides.
The fully analytic 2PN metric and equations of motion
derived in this work provide a basis for constructing
such ephemerides through numerical integration, thereby
supporting future interplanetary missions aimed at
testing fundamental physical laws.

\section*{Acknowledgments}

This work was supported by the National Key Research and Development
Program of China (No.~2021YFC2203003), the National Natural Science
Foundation of China (Grant No.~12247101), the Fundamental
Research Funds for the Central Universities (Grant
No.~lzujbky-2025-jdzx07), the Natural Science Foundation of Gansu Province
(Nos.~22JR5RA389 and 25JRRA799), and the ``111 Center'' under Grant No.~B20063.

We acknowledge the use of OpenAI's ChatGPT (GPT-6.2) model as an auxiliary tool
for cross-checking derivations and calculations independently obtained by
the authors and for assisting with language editing. All analytic and
numerical results and all scientific conclusions were independently
derived, reviewed, and verified by the authors, who take full responsibility
for the content of this work.

\section*{Code availability}

The accompanying C implementation of the analytic 2PN acceleration
will be made available in a public GitHub repository~\cite{Analytic2PNCode}.


\appendix
\renewcommand{\theequation}{\thesection\arabic{equation}}
\setupappendixstyle

\section{Justification of integration by parts with a local cutoff}
\label{app:ibp}

We justify Eq.~\eqref{eq:ibp-global} at a fixed field point
$\xv$ distinct from the particle positions. For mutually distinct
$B,C,D$, define
\begin{equation}
 F_{ij}(\xp)=\frac{K_{ij}^{BC}(\xp)}{|\xv-\xp|}.
\end{equation}
Although $F_{ij}$ is neither globally smooth nor compactly supported,
it is smooth near $\zv D$. Choose $\chi_D\in C_c^\infty(\mathbb R^3)$
equal to one near $\zv D$ and supported away from
$\xv$, $\zv B$, and $\zv C$. We split
$J_{BCD}=J^{\rm loc}_{BCD}+J^{\rm out}_{BCD}$, where
\begin{align}
 J^{\rm loc}_{BCD}&=
 \left\langle\partial'_i\partial'_j\frac1{r'_D},
 \chi_D F_{ij}\right\rangle,\nonumber\\
 J^{\rm out}_{BCD}&=\int\dd^3x'\,(1-\chi_D)F_{ij}
 \left(\partial'_i\partial'_j\frac1{r'_D}\right)_{\rm ord}.
 \label{eq:Jlocout}
\end{align}

Since $\chi_DF_{ij}\in C_c^\infty(\mathbb R^3)$ and
$\partial'_j(1/r'_D)$ is locally integrable, the definition
of distributional differentiation gives
\begin{align}
 J^{\rm loc}_{BCD}={}&-\int\dd^3x'\,
 \left(\partial'_j\frac1{r'_D}\right)
 \chi_D\partial'_iF_{ij}\nonumber\\
 &-\int\dd^3x'\,
 \left(\partial'_j\frac1{r'_D}\right)
 F_{ij}\partial'_i\chi_D.
 \label{eq:Jlocal}
\end{align}

For the outer part, $1-\chi_D$ vanishes near $\zv D$,
so the second derivatives of $1/r'_D$ are treated in the
ordinary sense. To account for the remaining singularities
of $F_{ij}$ and the unbounded integration region, we first
integrate over
\[
 \Omega_{R,\varepsilon}
 =B_R(0)\setminus
 \bigl(\overline{B_\varepsilon(\zv B)}\cup
 \overline{B_\varepsilon(\zv C)}\cup
 \overline{B_\varepsilon(\xv)}\bigr),
\]
with $R$ sufficiently large and $\varepsilon$ sufficiently small.
The products entering the integration by parts extend smoothly
across $\zv D$ by zero, since $1-\chi_D$ vanishes in a neighborhood
of $\zv D$. Ordinary integration by parts yields
\begin{align*}
 &\int_{\Omega_{R,\varepsilon}}\!\dd^3x'\,
 (1-\chi_D)F_{ij}\,
 \partial'_i\partial'_j\frac1{r'_D}\\
 &\quad=-\int_{\Omega_{R,\varepsilon}}\!\dd^3x'\,
 \left(\partial'_j\frac1{r'_D}\right)
 \partial'_i\!\left[(1-\chi_D)F_{ij}\right]\\
 &\qquad+\int_{\partial\Omega_{R,\varepsilon}}\!\dd S\,
 (1-\chi_D)F_{ij}
 \left(\partial'_j\frac1{r'_D}\right)\nu_i,
\end{align*}
where $\nu_i$ is the outward unit normal to the punctured domain.

All boundary contributions vanish in the limit.
Near $\zv B$ and $\zv C$, $K_{ij}^{BC}=O(1)$, giving
small-sphere contributions of $O(\varepsilon^2)$.
Near $\xv$, $F_{ij}=O(|\xp-\xv|^{-1})$, giving
$O(\varepsilon)$. At infinity, $K_{ij}^{BC}=O(|\xp|^{-1})$
and $F_{ij}=O(|\xp|^{-2})$, so the outer-sphere contribution
is $O(R^{-2})$.

Furthermore, differentiation of Eq.~\eqref{eq:kernel} gives
$\partial'_kK_{ij}^{BC}=O((r'_P)^{-1})$ near $\zv P$
for $P=B,C$, and $O(|\xp|^{-2})$ at infinity.
Consequently, $\partial'_iF_{ij}$ is at most
$O((r'_P)^{-1})$ near $\zv P$ for $P=B,C$,
$O(|\xp-\xv|^{-2})$ near $\xv$, and
$O(|\xp|^{-3})$ at infinity.
Both volume integrands decay as $O(|\xp|^{-5})$ at infinity
and are locally integrable. Taking $\varepsilon\to0^+$
and $R\to\infty$ thus gives
\begin{align}
 J^{\rm out}_{BCD}={}&-\int\dd^3x'\,
 \left(\partial'_j\frac1{r'_D}\right)
 (1-\chi_D)\partial'_iF_{ij}\nonumber\\
 &+\int\dd^3x'\,
 \left(\partial'_j\frac1{r'_D}\right)
 F_{ij}\partial'_i\chi_D.
 \label{eq:Jout}
\end{align}

Adding Eqs.~\eqref{eq:Jlocal} and \eqref{eq:Jout}
cancels the cutoff-derivative terms and yields
Eq.~\eqref{eq:ibp-global}, independently of the choice
of $\chi_D$. 

\section{Auxiliary integrals}
\label{app:auxiliary-integrals}

\subsection{Laplacian identities for $Q$}
\label{app:Q-laplacians}

The integral $Q_{\xv BCD}$ is convergent for mutually distinct
centers. To evaluate its Laplacian with respect to a particle
coordinate, isolate the corresponding $1/r$ kernel. For example,
write
\begin{equation}
 Q_{\xv BCD}=\int\dd^3x'\,\frac{a_B(\xp)}{r'_B},
 \qquad
 a_B(\xp)=\frac1{|\xv-\xp|r'_Cr'_D}.
\end{equation}
Since $a_B$ is smooth near $\zv B$, the distributional identity
$\Delta_B(1/r'_B)=-4\pi\delta^{(3)}(\xp-\zv B)$ gives
\begin{equation}
 \Delta_BQ_{\xv BCD}
 =-4\pi a_B(\zv B)
 =-\frac{4\pi}{r_Br_{BC}r_{BD}}.
 \label{eq:app-QB}
\end{equation}
The same local pairing applies at $C$ and $D$. For the field-point
Laplacian, isolate $|\xv-\xp|^{-1}$ instead; its coefficient is
smooth near $\xp=\xv$ because the field point is distinct from all
particles. These pairings yield all four results in
Eq.~\eqref{eq:Qlap}. In particular, the Laplacians are local delta
pairings, not the punctured-space Laplacians of the kernels.

\subsection{Common-cutoff evaluation of $\mathcal U_{BC;D}$}
\label{app:U-difference}

Although $\mathcal U_{BC;D}$ is absolutely convergent,
the two integrals obtained by splitting it diverge
logarithmically at infinity. We therefore introduce
a common spherical cutoff and define
\begin{equation}
 \mathcal C_{PD}^{(R)}(\xv)=\int_{|\xp|<R}\dd^3x'\,
 \frac1{|\xv-\xp|r'_Pr'_D},
 \qquad P=B,C.
\end{equation}
Set $g_{PD}(\xp)=\ln(r'_P+r'_D+r_{PD})$ and
$V(\xp)=|\xv-\xp|^{-1}$, so that
$\Delta_{\xp}g_{PD}=1/(r'_Pr'_D)$ away from
$\zv P$ and $\zv D$.

For sufficiently large $R$, apply Green's second identity
in the ball $|\xp|<R$ with small balls around $\zv P$,
$\zv D$, and $\xv$ removed. As their radii tend to zero,
the inner boundary terms at $\zv P$ and $\zv D$ vanish
because $g_{PD}$, $V$, and their first derivatives
are bounded there. The inner boundary at $\xv$
contributes $4\pi g_{PD}(\xv)$. Hence
\begin{equation}
 \mathcal C_{PD}^{(R)}=-4\pi g_{PD}(\xv)
 -\oint_{|\xp|=R}\dd S'
 \left(g_{PD}\partial_n V-V\partial_n g_{PD}\right).
 \label{eq:app-green-T}
\end{equation}
At large $R$, uniformly over the sphere,
\begin{equation}
 \begin{aligned}
 g_{PD}&=\ln(2R)+O(R^{-1}),
 &\qquad\partial_n g_{PD}&=R^{-1}+O(R^{-2}),\\
 V&=R^{-1}+O(R^{-2}),
 &\qquad\partial_nV&=-R^{-2}+O(R^{-3}).
 \end{aligned}
\end{equation}
Consequently,
\begin{equation}
 \mathcal C_{PD}^{(R)}=4\pi\left[
 \ln\frac{2R}{r_P+r_D+r_{PD}}+1\right]
 +O\!\left(\frac{\ln R}{R}\right).
 \label{eq:app-T-asymptotic}
\end{equation}

Taking the difference at the same cutoff cancels both
the common logarithmic divergence and the constant
term. By the absolute convergence of Eq.~\eqref{eq:Udef},
\begin{align}
 \mathcal U_{BC;D}(\xv)
 &=\lim_{R\to\infty}\left[
 \mathcal C_{BD}^{(R)}(\xv)
 -\mathcal C_{CD}^{(R)}(\xv)\right]\nonumber\\
 &=-4\pi\ln\frac{r_B+r_D+r_{BD}}{r_C+r_D+r_{CD}},
 \end{align}
which is Eq.~\eqref{eq:Uresult}. This common-cutoff limit
evaluates the convergent difference; it does not assign
separate finite values to the two divergent integrals.

\bibliographystyle{unsrtnat}
\bibliography{references}

\end{document}